%% file: main.tex
\documentclass[10pt,journal,letterpaper]{IEEEtran}
\usepackage[letterpaper,margin=0.965in,headheight=13pt,headsep=12pt,footskip=19pt]{geometry}
\usepackage{amsmath,amssymb,amsthm,graphicx,booktabs,array,cite,url,microtype,xcolor}
\usepackage{iftex}
\ifPDFTeX
  \usepackage[T1]{fontenc}
  \usepackage{newtxtext}
\else
  \usepackage{fontspec}
\fi
\usepackage{newtxmath}
\SetSymbolFont{operators}{normal}{OT1}{cmr}{m}{n}
\SetSymbolFont{operators}{bold}{OT1}{cmr}{bx}{n}
\SetMathAlphabet{\mathbf}{normal}{OT1}{cmr}{bx}{n}
\SetMathAlphabet{\mathbf}{bold}{OT1}{cmr}{bx}{n}
\usepackage[hidelinks,pdfencoding=auto]{hyperref}
\hypersetup{pdfauthor={Xingchen Liu},pdfsubject={Research manuscript},pdftitle={The Information Cost of Recomputing Vision Outputs From Bounded-Error Images}}
\newtheorem{theorem}{Theorem}

\newtheorem{proposition}{Proposition}
\theoremstyle{definition}

\allowdisplaybreaks[2]
\begin{document}
\markboth{MANUSCRIPT   /  IMAGE PROCESSING}{MANUSCRIPT   /  IMAGE PROCESSING}
\title{The Information Cost of Recomputing Vision Outputs From Bounded-Error Images}
\author{Xingchen Liu\\[-0.2ex]{\normalsize School of Mathematics, Sichuan University}}
\maketitle
\input{body}

\section*{Acknowledgment}
OpenAI Codex was used throughout this work to help develop and check mathematical arguments, write and run experimental code, analyze results, prepare figures and tables, and draft and revise the text, including the supplement. Google Gemini also suggested language edits.
\input{refs}

\typeout{ARTCOUNTS=\arabic{equation},\arabic{figure},\arabic{table},\arabic{section},\arabic{theorem},\arabic{proposition},\arabic{corollary},\arabic{lemma}}
\end{document}

\markboth{MANUSCRIPT  /  SUPPLEMENTARY MATERIAL   /  IMAGE PROCESSING}{MANUSCRIPT  /  SUPPLEMENTARY MATERIAL   /  IMAGE PROCESSING}
\title{Supplementary Material for The Information Cost of Recomputing Vision Outputs From Bounded-Error Images}
\author{Xingchen Liu\\[-0.2ex]{\normalsize School of Mathematics, Sichuan University}}
\maketitle

\setcounter{equation}{19}
\setcounter{figure}{2}
\setcounter{table}{3}
\setcounter{section}{9}
\setcounter{theorem}{7}
\setcounter{proposition}{2}
\input{suppbody}
\typeout{ARTCOUNTS=\arabic{equation},\arabic{figure},\arabic{table},\arabic{section},\arabic{theorem},\arabic{proposition},\arabic{corollary},\arabic{lemma}}

%% file: body.tex
\input{opening}
\section{Related Work}
\label{sec:related}
Function coding asks which information a receiver needs to compute an output \cite{orlitsky}. Charpenay \emph{et al.} study how much of the decoder's side information to reveal to the encoder for zero-error computation \cite{charpenay}. We fix a shared record and ask how many reconstructions suffice to cover its compatible sources. Lossless prediction from a compressed representation extends this perspective to a family of prediction tasks \cite{dubois}. Task-oriented near-lossless burst coding considers the impact of bounded input error on downstream enhancement \cite{jiang}. Our receiver also needs the image itself. We require a pointwise bound on that image and equality of specified outputs for each instance. A decoder may use task data internally before presenting pixels to the unmodified program.

For a finite alphabet and maximum distortion, classical zero-error results relate coding to covers of product sets \cite{hide,tuncel}. Our relative cost compares two covers of the same sources. Its fractional form agrees with the dilation of convex corners in graph entropy \cite{simonyi}. Indeed an external cell indicator belongs to $t$ times the downward closure of the convex hull of internal cell indicators precisely when a fractional cover of that cell has weight at most $t$. We give the covering argument to identify the images responsible for the difference. A message chosen before the base is observed instead leads to the zero-error coloring model \cite{witsenhausen}.

Injectivity results for real polyhedra give sup-norm retractions for difference inequalities \cite{pavon}. Contraction of isotonic regression on a chain is studied in \cite{yang}. We construct an integer decoder for the peak-error constraint and determine when a common reconstruction can meet this constraint without increasing the sum of squared errors (SSE) for any compatible source. The threshold representation of stack filters and their minimal path sets is classical \cite{stack,paths}. Both minimal positive and minimal negative sets enter our count of necessary reconstructions.

Error-bounded compressors for scientific fields offer a close precedent. TopoSZ preserves selected topological structure \cite{toposz}, and Gorski \emph{et al.} augment lossy compressors with topological guarantees \cite{gorski}. EXaCTz jointly preserves extremum graphs and contour trees \cite{exactz}. We ask how many distinct messages are necessary when a stored task leaves several outputs of a second program possible, or when a known output requires several different pixel repairs. Our treatment of edge hysteresis builds on the characterization of point-reaching sets in directed graphs \cite{bases}. We apply it to the induced target graph, impose a condition preventing leakage across its boundary and maintain the resulting test across image edits.

In the single-round parallel comparison problem, independent sets bound the number of candidates left after an adversarial comparison transcript \cite{valiant}. We use the same obstruction to bound a subsequent message. The pointwise gray-level intervals and a shared tie rule allow us to compute the exact residual candidate set for each observed transcript.

\section{Problem and Coding Model}
\label{sec:model}
Let $x\in\mathcal X=\{0,\ldots,255\}^n$ denote an image. The program $F$ includes all parameters, candidate sets, tie rules and any random seeds. For integer $B\geq 0$ we seek a raster in
\begin{equation}
 \mathcal{A}(x)=\{z\in\mathcal X:
 \|z-x\|_\infty\leq B,\ F(z)=F(x)\}.
 \label{eq:admissible}
\end{equation}
Throughout, a base raster $z$ is arbitrary subject to the peak guarantee, unless a particular encoder is specified. Thus the compatible set includes every image in the box consistent with the stored task. This models an interface that can outlive a particular compressor. Knowledge of the exact preimage of a bitstream can make the set smaller. We use a fixed-length message alphabet conditional on the record. A count $q$ corresponds to $\lceil\log_2 q\rceil$ bits on its own, or to $\log_2 q$ bits per copy when the count multiplies under repetition. We distinguish these alphabet costs from the sizes of the implemented variable-length packets.

\input{geometry}
\input{transfer}
\input{winners}
\input{blocks}
\input{values}
\section{Ambiguity after edge detection}
\input{tiles}
\input{results}
\input{edgechecks}

%% file: opening.tex
\begin{abstract}
An archive stores a bounded-error image and the exact output of a task on the original. How much additional information lets a later program reproduce a requested output directly from pixels? Given the decoded image and stored output, we characterize the smallest message alphabet that guarantees exact recomputation for every compatible source. Its size is the sum of the minimum reconstruction counts over all feasible outputs. Given pairwise comparisons, possible maximum locations are precisely the sinks whose propagated upper bounds reach the largest lower bound under the tie rule. For a positive integer tolerance, the worst-case count equals the independence number of the comparison graph. Scalar min--max filters lead to minimal threshold witnesses and overlapping maxima to minimal hitting sets. We bound the joint cost when comparisons cross block boundaries. Across 100 photographs, a decoder preserving all adjacent comparisons misidentified the maximum location in 137,398 of 960,000 $4\times4$ blocks. With the source available at encoding, adding 0.03923 bits per pixel to the comparison packet raised the total rate from 3.32889 to 3.36812 bits per pixel. All locations and comparisons were recovered with peak error at most four. Including framing, the increment was within 0.00462 bits per pixel of the conditional fixed-length minimum under the peak-error model.
\end{abstract}
\begin{IEEEkeywords}
Image coding, zero-error computation, bounded distortion, side information, pooling, edge detection.
\end{IEEEkeywords}

\section{Introduction}
Two source pixels have a known maximum of ten. The archive gives the decoded pair $(9,9)$ with a per-pixel error bound of one. Both $(10,8)$ and $(8,10)$ fit this record. Their only common reconstruction within the error bound is $(9,9)$, whose maximum is nine. One extra bit lets the decoder raise a pixel that attained ten. If the decoded pair is $(9,8)$, only the first pixel could have attained ten. The decoder can raise it without any additional bits.

Now suppose the program asks for the location of the brightest pixel. Does preserving every comparison between neighbors suffice? In a row of three pixels, both ends can exceed the middle without revealing which end is brighter. In some records, the individual gray-level bounds resolve the ambiguity. In others, even exact comparisons leave several candidates.

The archive contains a decoded raster $z$ and the output $H(x)$ of a task on the original image $x$. A later application runs a possibly different task $F$ on the pixels it receives. Those pixels must satisfy the original error bound and give the application exactly $F(x)$. While the encoder still has $x$, it can append a message to the record. How many distinct messages are necessary, and which outputs remain recoverable if the message is omitted?

We first compare supplying a task output separately with recomputing it from pixels. For integer difference constraints, we construct a decoder that preserves the peak-error bound. We also characterize when a single reconstruction can respect that bound without increasing the sum of squared errors for any compatible source.

When $H$ and $F$ differ, the record can admit several outputs of $F$. Each reconstruction returns just one output, so we sum the minimum numbers of reconstructions required for the individual outputs. We evaluate this sum for maximum locations given comparisons, scalar min--max filters and overlapping maxima. We also show how ambiguity can persist through nonmaximum suppression and hysteresis in an edge detector.

To turn the counts into packets, the encoder and decoder use the same base image and enumerate the candidates in the same order. For comparisons across blocks, dropping the crossing constraints after propagating bounds gives an upper bound on the joint count. Splitting those constraints into separate endpoint bounds gives a lower bound. We measure the bytes required for maximum values and locations separately. Total rates include the base image, the stored result and the repair data.

%% file: geometry.tex
\section{The cost of recomputing a result}
\label{sec:gap}
\subsection{What one codeword can represent}
Fix the program, dimensions and peak error. Write $Y_y=F^{-1}(y)$ for the set of inputs giving result $y$, called its fiber. An \emph{external} decoder supplies a pair $(z,y)$ and an application may read the supplied result. A decoder for \emph{recomputation} supplies pixels $z$ on which the application obtains $y$ by running $F$. We call the latter decoder internal. Either decoder may perform arbitrary processing and consume any fields in the codeword. All fields count. A requirement to use the unmodified raster from a standard codec is an additional restriction.

For any center $z\in\mathcal X$ the external cell is
\begin{equation}
 E_y(z)=Y_y\cap\{x:\|x-z\|_\infty\le B\}.
\end{equation}
An internal cell also requires $z\in Y_y$. Cells may overlap. On any nonempty source support $S\subseteq\mathcal X$, the minimum numbers of codewords $N_E(S)$ and $N_I(S)$ are the respective minimum numbers of cells covering $S$. An encoder chooses a covering cell and transmits its index. A codebook is fixed in advance for each support. Thus one word means zero index bits even if the common image and result are complicated.

Let $\tau(T)$ be the number of internal cells needed to cover $T$, and $\tau_f(T)$ the minimum total weight of nonnegative cell weights covering each point to weight at least one. Put
\begin{equation}
 K=\max_{y,z}\tau(E_y(z)),\qquad
 K_f=\max_{y,z}\tau_f(E_y(z)).
\end{equation}
\begin{theorem}[Cost of changing the decoder]\label{thm:cover}
For $m$ images with coordinatewise tasks and bounds, let $K_m$ be the largest ratio $N_I(S)/N_E(S)$ over arbitrary nonempty joint supports, using the corresponding product cells. Then $K_1=K$ and
\begin{equation}
 K_f^m\le K_m\le(1+m\ln|\mathcal X|)K_f^m .
 \label{eq:product}
\end{equation}
The worst extra fixed-length rate tends to $\log_2 K_f$ bits per image. It vanishes exactly when every subset of one fiber with sup-norm diameter at most $2B$ has a radius-$B$ center in that fiber.
\end{theorem}
\begin{proof}
Refine each external word by a minimum internal cover of its cell. Conversely, take the entire hardest external cell as the source support. This proves equality with the largest refinement size, also on products. Fractional cover numbers multiply for products of cells. Tensor the covering weights for the upper bound. For the lower bound, tensor optimal nonnegative dual weights on points, whose sum on each internal cell is at most one. Linear programming duality gives equality.

For a fractional cover of weight $w$, at least one internal cell covers a fraction $1/w$ of the currently uncovered points. After $\lfloor w\ln |T|\rfloor+1$ greedy steps a nonempty set $T$ is covered, since the remaining count is at most $|T|\exp(-k/w)$ after $k$ steps. Apply this to the product and use $w\ge1$. Rounding the two logarithms of codebook sizes to integer lengths changes their difference by less than one bit.

A fractional cover of weight one uses only cells containing the entire set. Finally, a finite set of integer images fits in a radius-$B$ box exactly when its coordinate ranges are at most $2B$. Round each coordinate midrange down to obtain an integer center. This proves the criterion.
\end{proof}

For example, take the four axial neighbors of $(1,1)$ in $\{0,1,2\}^2$ as a fiber, with all other labels unique. At $B=1$ a single external cell contains the four points. Each internal center misses its antipode. Thus $K=2$ but $K_f=4/3$ by assigning weight $1/3$ to each center and each dual point. On two copies any two proposed centers can be defeated by taking one antipode per coordinate. Three distinct diagonal centers suffice, giving $K_2=3$. On three copies, three proposed centers fail by the same argument, and four diagonal centers suffice. Thus $K_3=4$ costs two bits jointly versus three for separate refinement.

\subsection{Exact repair of comparisons at the decoder}
Many outputs specify integer inequalities
\begin{equation}
 l_i\le x_i\le u_i,\qquad x_v\ge x_u+w_{uv}.
 \label{eq:fiber}
\end{equation}
Discard self-loops, which are redundant in a feasible system. All remaining arcs have distinct endpoints. The bounds and arcs are known from $y$ alone. They exclude any private information about the source. A true comparison $x_i<x_j$ gives weight one from $i$ to $j$ and a false comparison gives weight zero in the opposite direction. Joint outputs simply combine the constraints. Selecting an extremum with a fixed priority at ties also has this form.

\begin{theorem}[Repair at every peak]\label{thm:cap}
For a nonempty fiber \eqref{eq:fiber}, let $D_{uv}$ be the maximum path weight from $u$ to $v$, allowing zero-length paths and using $-\infty$ if no path exists. Define
\begin{align}
 d_i&=\min_{v:i\leadsto v}(u_v-D_{iv}),\nonumber\\
 R^+(z)_v&=\max_{i:i\leadsto v}
  \{\max(l_i,\min(z_i,d_i))+D_{iv}\}.
 \label{eq:retract}
\end{align}
Then $R^+$ takes values in the fiber and
$\|R^+(z)-x\|_\infty\le\|z-x\|_\infty$ for every $x$ in it. Thus any packet supplying $z$ and $y$ can be decoded to pixels supporting recomputation at the same length.
\end{theorem}
\begin{proof}
Feasibility rules out positive cycles. Every feasible vector lies below $d$, and $d_v\ge d_u+w_{uv}$ along an arc. The clipped values are at most $d$. Their forward closure in \eqref{eq:retract} remains below $d$, respects lower bounds and satisfies all arcs by extending paths. A feasible input is fixed. Clipping, fixed translations and maxima are nonexpansive in the sup norm. Apply this to $z$ and the fixed point $x$.
\end{proof}

Neither the radius nor the source enters the map. Negating all intensities and reversing arcs gives a second repair $R^-$. The rounded-down average of the two is feasible because offsets are integers, and preserves every integer peak bound. If a fiber is a union of at most $t$ such systems, a supplied index of one system containing the source suffices at a cost of at most $\lceil\log_2 t\rceil$ bits. Different outputs can share pixels without cost when their joint fiber is one system.

\subsection{When total distortion is also protected}
Peak preservation need not preserve the sum of squared errors (SSE). Call a coordinate free if it varies across the fiber. Call two distinct free coordinates tied if their difference is constant throughout it.
\begin{theorem}[Simultaneous distortion guarantees]\label{thm:safe}
For a nonempty integer fiber \eqref{eq:fiber}, the following are equivalent.
\begin{enumerate}
\item For every decoded $z$ there is a single feasible $q$ with $\|q-x\|_2^2\le\|z-x\|_2^2$ for every $x$ in the fiber.
\item No two free coordinates are tied.
\end{enumerate}
Under the second condition one decoder preserves every peak bound and never increases $\sum_i\phi(z_i-x_i)$ for any common convex loss $\phi$ minimized at zero.
\end{theorem}
\begin{proof}
Pin constant coordinates, absorb their incident arcs into the bounds, and clip to the resulting intervals. Whenever an arc is violated set
\begin{equation}
 g=z_u+w_{uv}-z_v,\quad t=\lceil g/2\rceil,\quad
 (z_u,z_v)\gets(z_u-t,z_v+t)
\end{equation}
and clip both coordinates again. For every possible source the signed errors satisfy $e_u-e_v\ge g\ge t>0$. The two new errors before clipping lie between the old errors and have the same sum. Convexity proves the loss claim, and clipping moves errors toward zero. Since the endpoints are untied, some feasible source satisfies this arc strictly. For that source the pair's SSE drops by $2t(e_u-e_v-t)>0$ before clipping. Choose one such source per remaining arc for the proof. Their total SSE drops by at least two per move. With $m$ arcs this bounds the move count by $mn\,255^2/2$ without requiring the decoder to know these sources.

Conversely, partition free coordinates by constant difference. There are least and greatest feasible vectors by closure under coordinatewise minima and maxima. Start at the least. Among coordinates still below their greatest values, a tight outgoing arc always leads to another such coordinate. Contract the classes. A directed cycle of tight arcs between classes is impossible. Indeed, differences within a class are fixed, so summing the tight inequalities around a cycle forces each to be tight in every solution, merging those classes. A sink class can therefore be raised by one while holding all other coordinates fixed. Outgoing slack is integral and upper bounds permit the move. Repeat until the greatest vector is reached.

If a class has size $m>1$, take consecutive solutions $x,x'$ differing by a unit increase on that class. Form $z$ by raising just one of its coordinates in $x$. The two SSEs are $1$ and $m-1$. A feasible repair shifts the entire class by an integer relative to $x$. The first ceiling forces this shift to zero and the second requires a nonzero shift. This contradiction proves necessity.
\end{proof}

The extremal vectors follow from forward and reverse bound propagation. For two pixels constrained to be equal, $(1,0)$ can be repaired at peak one for either source $(0,0)$ or $(1,1)$, yet no single integer repair respects both SSE ceilings. This distinction matters when opposite comparisons disclose a tie. Testing just one orientation per edge with a common priority order avoids zero-weight cycles. One can test for ties by contracting strongly connected components of the tight arcs at the least vector after dropping fixed coordinates. A component must move as a unit, and distinct components can be separated by raising one together with all its tight successors. The proof still applies if the decoder has to protect only sources within any prescribed $B\ge1$ of $z$.

%% file: transfer.tex
\section{What can a later application recover?}
\label{sec:transfer}
\subsection{Answering a query and repairing a raster}
Let $H$ be the stored task. The record $(z,h)$ discloses precisely that the source belongs to
\begin{equation}
 C=C_H(z,h)=\{x\in\mathcal X:\|x-z\|_\infty\le B,\ H(x)=h\}.
\end{equation}
We consider nonempty records. The encoder sees $x$ and the record. Write $\tau_F$ for the internal cover number with task $F$, with value zero on the empty set. The least number of messages for supplying the answer alone is $|F(C)|$. The number for recomputing it is
\begin{equation}
 T_F(z,h)=\tau_F(C)=\sum_{y\in F(C)}\tau_F(C\cap Y_y).
 \label{eq:split}
\end{equation}
Indeed, a single raster returns just one result. Every message for that result must cover its assigned sources, and any such cover gives a decoder. Requiring both tasks to run again amounts to replacing $F$ by $(F,H)$. When each $F$-fiber satisfies \eqref{eq:fiber}, Theorem~\ref{thm:cap} gives one common repair per possible result, so $T_F(z,h)=|F(C)|$. This equality still holds for joint recomputation if both tasks have such fibers.

Let $T(F\mid H)$ denote the maximum of \eqref{eq:split} over records. Then $T(F\mid F)=K$. A finer stored result cannot increase $T(F\mid H)$ because the compatible sets only shrink. For an intermediate task $G$ let $D(G\mid H)=\max_{z,h}|G(C_H(z,h))|$. Then
\begin{equation}
 T(F\mid H)\le D(G\mid H)\,T(F\mid G).
 \label{eq:composition}
\end{equation}
Index $G(x)$ among the possible answers. This step can cost less than recomputation because $D(G\mid H)\le T(G\mid H)$. Use this result and the \emph{original} $z$ for the second message. Keeping $z$ prevents error accumulation. This argument allows each message to depend on the source. The supplement shows a different rate when it must be fixed before seeing $z$.

A cheaper upgrade can require a more expensive initial record. If $H$ must also be transmitted at a fixed $z$, the number of distinct pairs of stored label and repair index is $\sum_h T_F(z,h)$ over attainable $h$. This is at least $\tau_F(\{x:\|x-z\|_\infty\le B\})$, by joining the covers. Equality holds for $H=F$ by \eqref{eq:split}. For this fixed base and this request, also storing the assigned member of a minimum cover leaves one repair choice. Its index has already been paid for.

\subsection{When is omission irreversible?}
On each $H$-fiber join two images when their sup distance is at most $2B$. The answer is determined without a message precisely when $F$ is constant on each connected component. Two adjacent sources have a common decoded raster by the midpoint argument. Conversely, all sources in any one record are pairwise adjacent.

\begin{proposition}[Transfer from difference constraints]\label{prop:factor}
Suppose $B\ge1$ and every $H$-fiber has form \eqref{eq:fiber}. The following statements are equivalent on the entire cube.
\begin{enumerate}
\item $F(x)$ is determined by the record for every source.
\item There is a function $g$ with $F=g\circ H$.
\item Both tasks can be recomputed on one raster at the original peak bound with no additional message.
\end{enumerate}
\end{proposition}
\begin{proof}
For $x,y$ in one $H$-fiber consider the coordinatewise path
\[
 x^{(j)}=\min\{\max\{y,x-j\mathbf1\},x+j\mathbf1\},
 \quad j=0,\ldots,255 .
\]
Translation preserves the difference inequalities, as do pointwise minima and maxima. Each coordinate stays between its endpoints, hence inside its interval. Consecutive vectors differ by at most one in sup norm. Every fiber is therefore connected, proving the first implication. For the second, apply the repair for $H$ and use the factorization. Joint recomputation supplies the answer.
\end{proof}
For a general stored task the component qualification matters. For instance, an $H$-label shared only by gray levels 0 and 255 causes no ambiguity at $B=1$. In the opening maximum example with $H=F$, the answer is given, yet no one repair works for both sources at $z=(9,9)$.

%% file: winners.tex
\subsection{From pairwise comparisons to the maximum location}
On $m$ samples let $H$ record the winner on each edge of a fixed undirected graph $G$. Compare the pairs $(x_i,i)$ lexicographically, so the larger index wins a tie. The requested task returns the winner among all $m$ samples. Orient each observed edge from loser $i$ to winner $j$. It requires $x_j\ge x_i+\mathbf1_{\{i>j\}}$. These arcs form an acyclic graph, since the pairs strictly increase along them.

Close the bounds $\max(0,z_i-B)$ in forward topological order by raising successors as required. Close $\min(255,z_i+B)$ in reverse order by lowering predecessors. Denote the resulting vectors by $l,u$. In a feasible record these are the least and greatest compatible images. Each update is forced by an inequality, and each pass satisfies all arcs without crossing the opposite bounds.

\begin{theorem}[Exact number of possible winners]\label{thm:winners}
The minimum alphabet for restoring the maximum location and all recorded comparisons on a single raster is
\begin{equation}
 q(z,h)=\#\{i:\ i\text{ is a sink},\
 (u_i,i)\ge\max_j(l_j,j)\}.
 \label{eq:sinks}
\end{equation}
For $B\ge1$ its maximum over feasible records equals the independence number $\alpha(G)$. Both the count and the list for a given record take $O(m+|E(G)|)$ time.
\end{theorem}
\begin{proof}
Any winner must be a sink and satisfy the bound. Conversely, start with $l$ and raise the chosen sink alone to $u_i$. It has no outgoing inequality to violate and now wins. Each winner gives a distinct answer. Once its index is known, adding all comparisons against that winner yields a feasible difference system, so one reconstruction suffices by Theorem~\ref{thm:cap}.

Sinks are independent. For the reverse bound let $W$ be a maximum independent set. Set $z_i=1$ on $W$ and zero elsewhere. Raise any one member of $W$ to two to form a source. Every edge incident to $W$ still favors the endpoint in $W$. All sources therefore have identical comparisons but distinct winners. One forward and one reverse pass and a scan give the claimed complexity.
\end{proof}

On a $b\times b$ grid with four-neighbor comparisons the maximum is $\lceil b^2/2\rceil$. One checkerboard color attains it. Pairing consecutive vertices on a serpentine path proves the upper bound. For independent blocks with no crossing arcs the exact counts multiply. With crossing arcs, the product of block counts computed after dropping those arcs is an upper bound. We next bound this discrepancy using constraints shared by adjacent blocks.

\subsection{Choosing which comparisons to retain}
The independence obstruction also occurs in parallel maximum finding \cite{valiant}. Here it determines the number of remaining messages under a peak constraint, including ties. To guarantee at most $q$ choices for $1\le q\le m$ and $B\ge1$, a fixed graph needs exactly
\begin{equation}
 (q-b)\binom{a}{2}+b\binom{a+1}{2},
 \qquad m=qa+b,\quad 0\le b<q
\end{equation}
comparisons. Its complement must contain no clique of order $q+1$. Tur\'an's theorem \cite{turan} gives the bound, and $q$ balanced disjoint cliques attain it. With adaptive comparisons, $m-q$ suffice by eliminating one candidate per comparison. Queries may depend only on the public base and earlier outcomes. For necessity, follow a deterministic strategy on an all-one source with $z=\mathbf1$. After $d$ comparisons the undirected graph has at least $m-d$ components. Raising all samples of any one component to two leaves the transcript unchanged and selects a different winner for each component. These costs count comparisons made, separately from the storage of their outcomes.

%% file: blocks.tex
\subsection{Bounding the joint cost across windows}
\label{sec:joint}
Let $N$ count the distinct joint winner vectors compatible with one fixed record of the raster and \emph{all} comparisons. It is the minimum alphabet for joint recomputation by \eqref{eq:split}. Use disjoint blocks with one winner requested per block. Treat any leftover border as one more block with no winner request. Propagate the box bounds through the full graph once to obtain $l,u$.

For an upper bound, drop all arcs crossing block boundaries but retain $l,u$. For a lower bound, replace each crossing arc $i\to j$ of weight $w$ by two restrictions with an integer threshold $b_{ij}$
\[
 x_i\le b_{ij},\qquad x_j\ge b_{ij}+w.
\]
Choose a feasible reference $v$ and use $v_i\le b_{ij}\le v_j-w$ for all crossing arcs. Intersect these restrictions with $[l,u]$, then propagate the bounds again within each block. For either construction, let the count of a block be \eqref{eq:sinks} with its internal arcs and final bounds. A block without a request contributes one.

\begin{proposition}[Bounds from separated blocks]\label{prop:cuts}
Write $U$ for the product of the upper counts and $L(b)$ for the product of the lower counts. Then
\begin{equation}
 \max_b L(b)\le N\le U\le\prod_W q_W ,
 \label{eq:cuts}
\end{equation}
where $q_W$ ignores crossing arcs before any propagation. The maximum may use any nonempty collection of feasible splits.
\end{proposition}
\begin{proof}
The full bounds hold for every source. Dropping arcs after propagation can only enlarge the source set and leaves a Cartesian product. Each factor lies in the original local box, proving both upper inequalities. The split restrictions imply every crossing arc and admit the reference $v$. Every combination of the internal winners in the restricted blocks therefore occurs in a common feasible image. Theorem~\ref{thm:winners} supplies the count in each factor.
\end{proof}
Three choices of $b_{ij}$ are $l_i$, $u_j-w$ and $\lfloor(l_i+u_i)/2\rfloor$. Their references are $l$, $u$ and the rounded-down midpoint, feasible since the offsets are integers.

A fourth split uses the minimum value needed for each candidate $i$ to win its block $W$. Define
\[
 r_i(l)=\max_{j\in W}\bigl(l_j+\mathbf1_{\{j>i\}}\bigr).
\]
Start at $l$ and raise every upper candidate to $r_i(l)$ simultaneously. Each such value is at most $u_i$ by \eqref{eq:sinks}. Propagate the increases through the full graph to obtain $v$. Since $u$ is feasible, propagation cannot exceed it. Use $b_{ij}=v_i$ and reapply the split to the original $[l,u]$. The simultaneous increases define a reference only. Each block may realize its winners on different images.

All four splits take a constant number of graph passes. We keep the largest product per record. The supplement gives an exact test for whether a single split can retain any prescribed lists. For coding we use the upper lists, then restore every crossing arc for raster repair.

%% file: values.tex
\section{When a value is known but its witness is missing}
\subsection{A local formula for min--max filters}
Suppose the archive already gives the value $t=F(x)$ of a scalar expression formed by minima and maxima without constants. The decoder must make this same expression return $t$. Thresholding commutes with each operation \cite{stack,paths}, so $F(x)\ge t$ exactly when $\{i:x_i\ge t\}$ wins under a monotone Boolean rule. Call a winning set minimal if none of its proper subsets wins.

\begin{theorem}[Conditional scalar cost]\label{thm:localvalue}
For any nonempty cell $E_t(z)$ the integer and fractional internal cover numbers agree. Write their value as $q_z(t)$. If $F(z)=t$ then $q_z(t)=1$. If $F(z)<t$, put
\[
 P=\{i:z_i\ge t\},\qquad C=\{i:t-B\le z_i<t\}.
\]
For $t\le B$ the cost is one. For $t>B$ it is the number of inclusion-minimal $W\subseteq C$ such that $P\cup W$ wins. If $F(z)>t$, apply the preceding rule to $255-z$, target $255-t$ and the expression with minimum and maximum interchanged.
\end{theorem}
\begin{proof}
If $F(z)<t\le B$, raise all entries below $t$ to $t$. This stays within $B$ of any source in the cell, including a source equal to zero at a changed position. The set above $t$ is unchanged and loses. For $t>B$, every compatible source has a minimal $W$ as in the statement among its positions with $x_i\ge t$. Raise just the entries in $W$ to $t$. Each change moves toward that source. The set at or above $t$ wins and the set strictly above $t$ still loses.

For each minimal $W$ form the source
\[
 x_i^W=
 \begin{cases}
 t,& i\in W,\\
 \max(t,z_i-B),&i\in P,\\
 \max(0,z_i-B),&\text{otherwise}.
 \end{cases}
\]
It belongs to the box and has value $t$, since $P$ loses. Outside $P\cup W$ it is strictly below $t-B$. Any center shared by two distinct such sources can reach $t$ only on $P\cup(W\cap W')$, which loses by minimality. Thus every internal cell covers at most one of these sources. The packing proves the fractional lower bound. Intensity reversal is an isometry and exchanges the two operations.
\end{proof}

\textit{The worst possible record.}
Let $\mathcal W$ be the minimal winning sets and $\mathcal D$ the minimal sets whose complements lose. Each minimal $W$ in the theorem is the difference from $P$ of some global minimal winning set contained in $P\cup W$. The dual rule uses $\mathcal D$. For $1\le B\le254$ the respective upper bounds are attained by $z=B\mathbf1$, $t=B+1$ and by its intensity reversal. Hence
\begin{equation}
 K=K_f=\max\{|\mathcal W|,|\mathcal D|\}.
\end{equation}
For the $j$th largest of $m$ entries this is $\max\{\binom{m}{j},\binom{m}{j-1}\}$. A maximum costs up to $\log_2 m$ extra bits per block in the repeated problem. For odd medians the cost per sample approaches one bit. Each family is an antichain, so this order is extremal. The initial segments of a random permutation encounter an antichain at most once, and encounter a specified size-$j$ member with probability $1/\binom{m}{j}$.

\subsection{Two ways to send a maximum}
Let $M=\max_i z_i$. Every integer $t$ from $\max(0,M-B)$ to $\min(255,M+B)$ is attainable, by clipping or raising one maximum. The exact counts reduce to
\begin{align}
 q_z(t)&=\begin{cases}
 1,&t\le\max(M,B),\\
 |\{i:z_i\ge t-B\}|,& t>\max(M,B),
 \end{cases}\label{eq:qmax}\\
 J(z)&=\sum_{t\ \mathrm{attainable}} q_z(t).
 \label{eq:jmax}
\end{align}
For $t\le M$ cap every entry at $t$. For $M<t\le B$ set the entire block to $t$. Otherwise raise one eligible position containing a source maximum. An existing value record needs only the rank of that position among the candidates. If the value must also be sent, $J(z)$ counts the smallest joint alphabet by \eqref{eq:split}. For independent blocks, both constructions and packings multiply, including the union of the packings for distinct values in the joint case.

For $z=(9,9,7,3)$ and $B=1$, the possible maxima are $8,9,10$ and the respective counts are $1,1,2$. Four joint choices suffice. A separate fixed-length value field already costs two bits for one block. Suppose instead that the maxima are independent and uniform on the three values. For $m$ blocks, encode the entire value sequence in $\lceil m\log_2 3\rceil$ bits, then send one witness bit for each ten. The expected cost per block tends to $\log_2 3+1/3\simeq1.9183$ bits, below the two bits of the fixed-length joint code.

\subsection{Overlapping maxima}
Let $y_j$ be the known maximum on each nonempty window $A_j$. Discard unused samples and put $c_i=\min_{j:i\in A_j}y_j$. A sample can witness $y_j$ only when its cap $c_i$ equals $y_j$. Form a residual family by removing windows with $y_j\le B$ and those containing a position with $c_i=y_j$ and $z_i\ge c_i$. For each remaining window retain the edge
\begin{equation}
 D_j=\{i\in A_j:c_i=y_j,\ z_i\ge c_i-B\}.
\end{equation}
\begin{theorem}[Shared witnesses]\label{thm:overlap}
In a feasible record, the exact integer and fractional costs equal the number of inclusion-minimal hitting sets of the residual edges. The empty family has one such set, the empty set.
\end{theorem}
\begin{proof}
Clip $z_i$ to at most $c_i$. Set every position with $c_i\le B$ to its cap. These operations preserve the bound for all sources and supply the removed windows. In any source, positions reaching their caps hit every residual edge. Choose a minimal hitting subset $T$ of them and raise those positions to their caps. All maxima are now correct.

Conversely, for each minimal $T$ put $x_i=c_i$ when $i\in T$, $c_i\le B$ or $z_i\ge c_i$, and put $x_i=\max(0,z_i-B)$ otherwise. Feasibility implies $z_i-B\le c_i$ and every chosen cap is attainable. This source supplies every window. At an eligible position of a residual window outside $T$, the source lies strictly below $c_i-B$. Positions with $c_i=y_j$ and $z_i<c_i-B$ are likewise too low. Thus a common internal center for two such sources would have to hit the residual edges with $T\cap T'$, impossible for distinct minimal sets.
\end{proof}
For example, at $z=B\mathbf1$ and common target $B+1$ with $1\le B\le254$, two disjoint pairs require four choices. For windows $\{1,2\},\{2,3\}$ only $\{2\}$ and $\{1,3\}$ remain. Counting general minimal hitting sets can be expensive. The disjoint maximum and comparison codes below need only linear scans.

%% file: tiles.tex
The cost of a missing witness can persist in a complete detector. We construct two inputs per tile that give the same final edge map. Their only common reconstruction loses a seed.
\label{sec:tiles}
Consider unblurred Canny with $3\times3$ Sobel derivatives, sum of absolute derivatives, strict thresholds 50 and 150, and eight-neighbor hysteresis \cite{canny,cvcan}. A retained local maximum above the lower threshold is open. A seed exceeds the higher threshold. Every open component with a seed is returned.
\begin{theorem}[Ambiguity in one raster]\label{thm:tiles}
For each integer $1\le B\le4$, there are supports on rectangular arrays of $k$ tiles of size $5\times5$ for which one external word suffices but exact recomputation needs $k$ bits. On a $7\times7$ version of the tiles the minimum fixed length allowing at most $d$ wrong edge pixels per image is exactly
\begin{equation}
 \max\{0,k-\lfloor d/8\rfloor\}\ \text{bits}.
\end{equation}
\end{theorem}
\begin{proof}
In centered column and row coordinates $(u,v)$ let $s(u)=-1$ for $u<0$ and $+1$ otherwise. Choose each tile sign $t\in\{-1,1\}$ independently and set
\begin{equation}
 x_t(u,v)=128+h\mathbf1_{\{u=v=0\}}+Bt\,s(u),
 \qquad h=75-2B .
\end{equation}
The midpoint has $t=0$. In the central $3\times3$ square write $q(i)=2-|i|$. Direct correlation gives
\begin{align*}
 G_x&=-huq(v)+8Bt\mathbf1_{\{u\le0\}},&
 G_y&=-hvq(u).
\end{align*}
Away from that square there is no impulse in the stencil. The magnitude is at most $12B\le48$ because either signed sum of Sobel kernels has absolute sum 12. This includes seams and replicated borders. At the center the magnitude is at most 32. On the surrounding ring the smallest magnitude is at least $2h-8B\ge102$. At a corner the smaller to larger absolute derivative ratio is at least $35/67$, and at an axial point it is at most $32/134$. These lie strictly on the required sides of the diagonal-bin cutoff near $0.414$. The signs point along the corresponding radial lines. Suppression therefore compares each ring site to the center and an exterior site and retains it. The vertical neighbors of the center have magnitude $2h+8B=150+4B$ for either input sign. Each input gives exactly the eight ring pixels. At the midpoint every ring magnitude is $2h=150-4B$ and there is no seed.

The all-midpoint raster and the common target form one external word. If two inputs share an internal word, any tile where their signs differ is forced pixel by pixel to its midpoint. Its ring cannot be reached from another seed without returning a forbidden pixel outside the ring. Hence exact recomputation separates all $2^k$ inputs.

In a seven-wide tile forced to its midpoint, every stencil at distance two in the sup norm is wholly inside the tile and has zero gradient. All eight ring pixels are necessarily lost, regardless of the reconstruction elsewhere. Thus a word can leave at most $\lfloor d/8\rfloor$ signs undetermined. Counting sign patterns proves the lower bound. Encoding the remaining signs in a fixed order and placing midpoint tiles at the omitted positions attains it.
\end{proof}

\begin{figure}[t]
\centering
\includegraphics[width=\columnwidth]{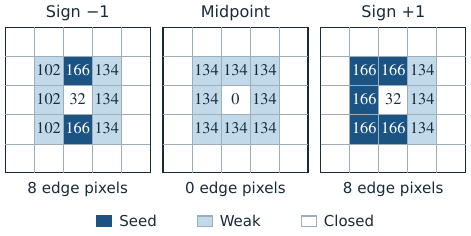}
\caption{A tile at peak error four. Entries give $|G_x|+|G_y|$ before suppression. Shading marks the resulting states. Both inputs activate the same eight pixels. Their only common reconstruction within the bound has no seed.}
\label{fig:tile}
\end{figure}
For the first construction the extra cost is $1/25$ bit per pixel. This is a worst-support statement about growing images with ordinary seams. The detector runs once on the entire raster, including seams. The second construction shows how allowing output errors changes the optimum on a specified support.

%% file: results.tex
\section{What the messages cost on photographs}
\subsection{Common inputs and interfaces}
All photograph experiments use the 100 test images of BSDS300 \cite{bsds} at native resolution. We decode to color and convert to eight-bit grayscale using OpenCV. The 15,440,100 samples include incomplete blocks along the bottom or right. Such samples count toward file size and error, but have no block task. All adjacent comparisons, including those across blocks and on incomplete borders, are retained for the location experiment. We use complete JPEG-LS streams \cite{loco,standard,charls}. Unless specified otherwise, the base has $\mathrm{NEAR}=B=4$ and occupies 3,835,364 bytes. We checked common grayscale hashes and, where available, decoded-base or packet hashes.

Each test decodes the actual packet and scores the pixels it returns. Rates divide total bits by all input samples. The equal image sizes give each photograph equal weight. The distributions below describe variation across these images. The counts of pixels and blocks quantify the extent of verification. We use these photographs for several comparisons, without fitting a model or estimating an unseen population rate.

\subsection{Restoring recorded maximum values}
For each complete, nonoverlapping $2\times2$ or $3\times3$ block, the external baseline stores the rank of the source maximum $t$ among attainable values and leaves the raster unchanged. Five formats support recomputation from pixels. The first sends a maximum position in every block. The second sends one only when $t>\max(M,B)$, and the third compresses these positions with zlib. The fourth uses the joint alphabet \eqref{eq:jmax}. The fifth appends a position ranked among the candidates in \eqref{eq:qmax} to the value stream. All five choose the first source maximum in raster order when needed and yield identical rasters for each image and block size.

\begin{figure*}[t]
\centering
\includegraphics[width=\textwidth]{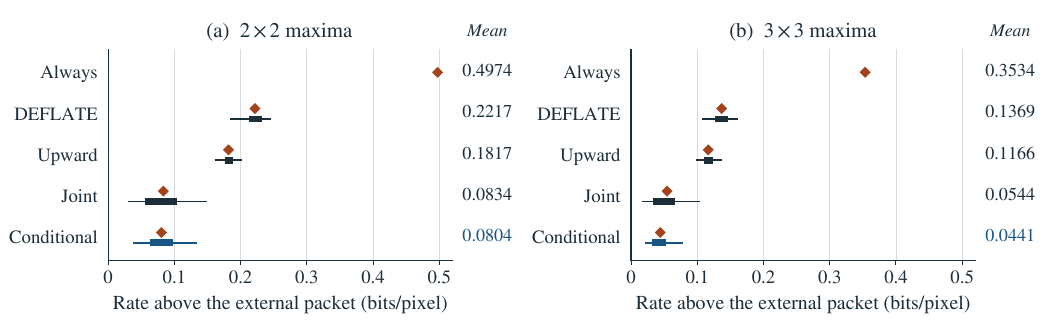}
\caption{Additional rate above the packet supplying maximum values separately on 100 BSDS300 images. Diamonds and numbers give means. Thick segments span the interquartile range and thin segments the 5th to 95th percentiles across images. Sending a full position for every block has constant overhead.}
\label{fig:rates}
\end{figure*}

The $2\times2$ base has 3,307,026 incorrect values among 3,840,000 blocks. Of 1,402,552 blocks needing an upward witness above the boundary, only 783,072 have more than one eligible position. The conditional packet adds 155,098 bytes to 5,359,072 external bytes. Sending every index adds 960,000 bytes. The corresponding $3\times3$ counts are 1,471,151 errors among 1,712,000 blocks, 564,815 upward cases and 326,132 ambiguous cases. Conditional coding adds 85,066 bytes to 4,513,896, against 682,100 for every index.

Conditional coding adds 0.08036 and 0.04408 bits per pixel for $2\times2$ and $3\times3$ blocks (Fig.~\ref{fig:rates}). At both sizes it saves space on all 100 images over sending a full index for each required upward witness. Joint coding adds 0.08338 and 0.05441 bits per pixel. Because packet length depends on the labels and byte rounding, conditional coding beats joint coding on 45 images at $2\times2$ and 74 at $3\times3$. Before sending the value stream, the encoder can use the existing mode byte to select the shorter format per image. This saves another 8,875 and 1,585 bytes over conditional coding, reducing the increments to 0.07576 and 0.04325 bits per pixel.

All 1,200 decodes across 100 images, two block sizes and six formats returned the correct maxima. The external baseline retained the base mean squared error of 6.227. All five repair formats kept peak error at or below four, with mean squared errors of 4.296 for $2\times2$ blocks and 5.213 for $3\times3$ blocks.

\input{observations}
\subsection{Adding maximum locations to the comparison packet}
We reuse exactly the packets in Table~\ref{tab:packet}. The new request is the last maximum in raster order for each complete block. Despite repairing every comparison, pair transfers still leave a wrong winner on every photograph at both block sizes. For $4\times4$ blocks they miss 14.31\% of the locations. For $8\times8$ the fraction is 22.70\%. These errors measure a particular decoder. Theorem~\ref{thm:winners} describes what the record alone guarantees.

We compute the exact candidate set inside each block using internal arcs and the peak box. We rank the true winner in that set. Once the ranks are decoded, we restore all comparison arcs, add those asserting the requested winners and apply the upper caps and forward closure of \eqref{eq:retract} on the entire image. No true pixel value is used by the decoder. Every new arc increases the same source pair $(x_i,i)$, so the joint graph is acyclic. We use disjoint local candidate sets for coding to avoid enumerating full-image winner vectors. Cross-block comparisons and the precise JPEG-LS preimage can reduce the true number of possibilities.

\begin{table}[t]
\caption{Adding winner locations to a 3.32889 bit/pixel comparison packet. Rates include both packets and all framing. The log sums describe alphabets before byte rounding.}
\label{tab:winners}
\centering\footnotesize
\begin{tabular}{@{}lrr@{}}
\toprule
Quantity & $4\times4$ & $8\times8$\\
\midrule
Complete blocks &960,000&240,000\\
Base location errors &372,767&102,122\\
Errors after pair transfers &137,398&54,490\\
Blocks with $q>1$ &486,465&156,968\\
Largest observed $q$ &8&21\\
Sum of log$_2$ sink counts &1,212,348&673,638\\
Sum of log$_2 q$ &615,560&273,009\\
Fixed index bytes &480,000&180,000\\
Candidate index bytes &78,846&34,610\\
Full rate with fixed indices &3.57785&3.42241\\
Full rate with candidate ranks &3.37000&3.34708\\
\bottomrule
\end{tabular}
\end{table}

Including five more header bytes per photograph, the increments are 0.04111 and 0.01819 bits per pixel (Table~\ref{tab:winners}). All locations and 30,800,000 comparisons per run agree with the source. Peak error remains four. The closure yields MSE 6.270 and 6.247. It does not retain the SSE reduction of the earlier pair transfers. 
\subsection{Protecting both tasks and total distortion}
The same packet permits a stronger decoder. Begin with the earlier pair-transfer raster and impose the winner arcs alongside all original comparisons. Apply the pair transfers of Theorem~\ref{thm:safe} until every inequality is satisfied. The augmented graph is still acyclic. Every move preserves the previous peak bound and cannot increase SSE against any compatible source. If SSE stays fixed against a particular source, a move must transfer one unit forward along an arc without clipping. A topologically weighted sum then increases strictly. The finite state space therefore rules out cycling even without explicitly pinning fixed coordinates.

We checked the packet and initial raster hashes before repeating this step on every photograph. For $4\times4$ and $8\times8$ blocks respectively, MSE decreases from 4.213 to 4.150 and 4.184. Each image improves strictly at both sizes. Both tasks remain exact and peak error is four. The guarantee is nonincrease relative to the starting raster. Against the rounded-average decoder in Table~\ref{tab:packet}, the corresponding win counts drop to 79 and 62 out of 100. The two comparison-only decoders use the shorter packet without the location suffix. Extra computation replaces the earlier one-pass closure, with no additional bytes. The median numbers of nonempty parallel rounds are 51.5 and 39.5, but the maxima reach 1179 and 1602.

%% file: observations.tex
\subsection{Several decoders for the same packet}
We tested the distinction between peak and total error on the 100 test photographs of BSDS300 \cite{bsds}, retaining their original dimensions. The task tests whether the right neighbor is darker, then whether the lower neighbor is darker, at all valid locations. False comparisons orient weak arcs in raster order. Any directed cycle would have to contain only weak arcs, which is impossible. In particular there are no moving ties. To see this, at the coordinatewise least vector a free coordinate can be raised by one together with all its tight successors. Of two free vertices choose one with no tight path to the other and raise it with all its tight successors.

Each packet contains a four-byte big-endian base length, the JPEG-LS stream at $\mathrm{NEAR}=4$, and a zlib level-six stream. The last field corrects the comparisons computed on the base image by exclusive-or. We pack horizontal then vertical bits, each in raster order, most significant bit first. The decoder has no original pixels. The 3,835,364 base bytes, 400 header bytes and 2,589,037 correction bytes total 3.329 bits per pixel. Every row in Table~\ref{tab:packet} uses these same 6,424,801 bytes. We score the decisions recomputed from the pixels even when the stored record already gives the correct result.
\begin{table}[t]
\caption{Identical packets, different decoded pixels. The final column counts images with lower SSE than the base. All peak errors are four.}
\label{tab:packet}
\centering\small
\begin{tabular}{@{}lrrr@{}}
\toprule
Output raster & Wrong bits & MSE & Lower SSE\\
\midrule
Base &5,173,438&6.227&0\\
Forward closure &0&6.239&64\\
Reverse closure &0&6.278&63\\
Rounded average &0&4.199&100\\
Pair transfers &0&4.213&100\\
\bottomrule
\end{tabular}
\end{table}
The transfer rule removes every error across 30,800,000 comparisons. We process disjoint pairs in four groups, horizontal with even then odd left column, followed by vertical with even then odd top row, using zero-based indices. We clip to the eight-bit range. Fixed coordinates need no special treatment on this acyclic graph. At constant SSE relative to a feasible source, every move must be one unit forward on a tight arc without clipping. The topologically weighted sum of intensities then increases, so the algorithm terminates. The 17,665,258 moves required 5 to 1065 nonempty passes per image (median 45.5). The rounded average of the two closures also reduced SSE on all these images. It lacks the uniform guarantee. For $x=(1,1)$, $z=(1,0)$ and a single constraint $x_1\le x_2$, the rounded average is $(0,0)$ and doubles SSE.

%% file: edgechecks.tex
\input{measurebounds}
\subsection{The edge detector on photographs}
We verified the tiled Canny predictions in Fig.~\ref{fig:tile} against an integer implementation and OpenCV 4.11 and 4.12. For each size and peak, all $3^9$ layouts on a three-by-three grid allowed either sign or a midpoint in each tile. Across 157,464 rasters per build every one of the 52,435,512 pixels agreed. These finite checks cover seams and borders. The argument in Theorem~\ref{thm:tiles} covers arbitrary grid sizes.

For Canny the tile construction guarantees an obstruction in the worst case. We separately measure two realizable interfaces on the photographs. In the first the application sees only the decoded pixels of a single lossless JPEG-LS stream. We take the original image and search within peak four for a more compressible raster giving the same final map. The supplement describes the local update test and the finite search. A control preserves each local state before hysteresis. We allow the final-map search to fall back to the control and require no larger SSE on each photograph.

On average, lossless coding of the source takes 4.633 bits per pixel. Preserving all states takes 4.175 and preserving the final map takes 4.102. The last stream is smaller than the control on 99 photographs. All 15,440,100 recomputed decisions agree with the originals. Ordinary JPEG-LS at $\mathrm{NEAR}=1,\ldots,4$ fails to reproduce the complete map on all 400 trials.

The second interface adds a compressed map or its correction to a JPEG-LS stream. Under the same per-image SSE ceiling as the selected final raster, it averages 2.341 bits per pixel and uses fewer bytes on every photograph. The observed gap between the two procedures does not bound the minimum repair cost from below. Whether each external packet admits a common Canny repair for all compatible sources remains open.

\section{Conclusion}
Recomputation depends on which outputs remain feasible and how many reconstructions each requires. Known pairwise comparisons permit a common repair. A known maximum may still require a witness location. Even on a connected raster, a complete edge map can leave independent choices in different tiles.

Conditional counts give block indices. Propagating bounds across blocks lowers the measured rate. Splitting crossing constraints gives a lower bound, and our test detects when a split attains the upper count. How can we compute the exact joint count efficiently in the remaining cases? How much can it fall when the decoder knows the precise source set of a given codec?

%% file: measurebounds.tex
\subsection{How close is the code to the joint minimum?}
We now retain the comparison prefix and use the upper sets of Proposition~\ref{prop:cuts} for the ranks. Global propagation eliminates candidates in 35,884 and 15,673 blocks. The suffix shrinks on 100 and 99 photographs, respectively. Decoding recovers the same locations and the same forward-closure raster as before. The benefit comes from removing impossible choices before packing.

\begin{table}[t]
\centering\footnotesize
\caption{Accounting for comparisons across blocks. The first four rows sum log counts over the 100 records, in bits rounded to the nearest integer. File sizes include byte rounding.}
\label{tab:jointbounds}
\begin{tabular}{@{}lrr@{}}
\toprule
Quantity & $4\times4$ & $8\times8$\\
\midrule
Lower bound, first three splits &423,426&229,831\\
Lower bound, best of four &534,474&252,652\\
Upper bound, propagated intervals &586,524&264,115\\
Upper bound, local intervals &615,560&273,009\\
Rank bytes after propagation &75,220&33,516\\
Increment over comparison file (bpp) &0.03923&0.01762\\
Total rate (bpp) &3.36812&3.34652\\
\bottomrule
\end{tabular}
\end{table}

For record $a$ let $D_a$ be the transmitted increment in bits, including its five-byte header, and $L_a$ the largest of the four split products. Its length above the optimal fixed length is bounded by
\[
 D_a-\lceil\log_2 N_a\rceil
 \le (D_a-\log_2 U_a)+\log_2(U_a/L_a).
\]
The first term accounts for framing and byte rounding. The second bounds the possible overcount in the alphabet. The fourth split raises the lower bound on 100 and 99 images, respectively. Summing over the records and dividing by 15,440,100 pixels gives gaps of at most 0.004617 and 0.001262 bits per pixel. For example, the first bound uses $8(75{,}220+500)$ transmitted bits and a lower log count of $534{,}474.17$ bits. Each conditional code must work for every source in the peak box with the recorded comparisons. These bounds do not apply to an expected length under a source distribution or to a smaller preimage inferred from a specific codec.

%% file: refs.tex
\IEEEtriggeratref{8}

%% file: suppbody.tex
\section{Further guarantees and finite checks}
\input{list}
\input{cross}
\input{globalq}
\section{Experimental details}
\input{packets}

\subsection{Verification of the decoder results}
These checks exhaust small instances with a limited intensity alphabet. The programs record counts and fail on a discrepancy. The image tests below use the original eight-bit range.

\textit{Cover sizes (E108).}
On the $3\times4$ grid with $B=1$, we enumerated all 4095 nonempty choices of a fiber and all its nonempty subsets. Across 527,345 fiber--subset pairs, exact set-cover dynamic programming gave the predicted worst ratio for each fiber. For the four-point example, the minimum internal cover sizes for one, two and three copies were 2, 3 and 4. The fractional primal and dual witnesses have values $(4/3)^m$.

\textit{Comparison repairs (E108, E109 and E111).}
For each of the six directed arcs on three coordinates choose absence or weight $-1,0,1$. On $\{0,1,2\}^3$, 1905 of 4096 systems are feasible. Forward closure after clipping fixed all solutions and was nonexpansive on 668,655 pairs. For every feasible system and every one of 27 decoder inputs we tested every feasible repair against all possible sources. Exactly 928 systems admitted a single SSE-safe repair at every input. All lacked free ties. Each of the remaining 977 systems had a conflicting pair of sources a single gray level apart. Separately we checked the shared-threshold list using exact rational projections on the 407 distinct fibers. All 120,609 distinct fiber--input--source triples met the peak requirement and expected SSE bound.

\textit{Filtering (E110).}
We enumerated 189 nonconstant monotone Boolean rules on one to four inputs using $\{0,1,2\}$ and peak one. Exact search on 33,691 nonempty cells agreed with the predicted worst cover for every rule. We also checked the overlapping-window formula at peak one on $\{0,1,2,3\}$ using all nonempty families of distinct nonempty windows on up to three samples and all pairs of distinct two-sample windows on four samples. The 150 families gave 4380 attainable family--output combinations and 95,814 nonempty cells. Every computed maximum matched its worst-case hitting set count.

\textit{Raster tests (E106 and E107).}
The comparison experiment used pyjpegls 1.5.1, zlib 1.2.13 and the same grayscale conversions as the edge experiment. The lengths and pixel errors of the base streams were cross-checked against the near-lossless controls. Repeating the run reproduced the per-image records. For the Canny construction we compared Sobel arrays on the central square and the final output on every pixel, including seams and borders. The midpoint in a seven-wide tile has a zero-gradient shell at distance two. We also checked the predictions when the first $i$ signs were retained for each $0\le i\le9$ and all $2^9$ choices of original signs. The edge error count was $8(9-i)$ throughout.

\section{Searching for a raster with a fixed edge map}
\input{edgetest}

\input{refs_supp}

%% file: list.tex
\subsection{A short list of reconstructions for convex loss}
\label{sec:shortlist}
Let $P$ be the real polytope with integer bounds $[l_i,u_i]$ and constraints $x_v\ge x_u+w_{uv}$ with integer weights. Its integer points form a nonempty fiber. Let $z$ be the decoded integer raster.

\begin{theorem}[A list for convex distortion]
\label{thm:shortlist}
From $P$ and $z$ alone, the decoder can construct a list of at most $1+\lfloor n/2\rfloor$ rasters in the fiber. For every source $x$ in the fiber, every listed raster preserves the peak bound $\|z-x\|_\infty$. Given any convex function $\phi$ minimized at zero, some listed $y$ also satisfies
\[
 \sum_i\phi(y_i-x_i)\le\sum_i\phi(z_i-x_i).
\]
The choice of $y$ may depend on $x$ and $\phi$.
\end{theorem}
\begin{proof}
Fix a source $x$ in the fiber. Let $p$ be the Euclidean projection of $z$ onto $P$ and $\psi$ the convex, piecewise linear interpolant of $\phi$ at the integers. Choose a nondecreasing $g(t)\in\partial\psi(t)$ with $g(0)=0$.

The vector $z-p$ is a nonnegative combination of active outward normals. On a tight arc $(u,v)$, feasibility gives $p_v-p_u=w_{uv}\le x_v-x_u$. Thus $p_u-x_u\ge p_v-x_v$, so the vector with entries $g(p_i-x_i)$ has nonnegative inner product with $e_u-e_v$. At an active upper or lower bound, $p_i-x_i$ is respectively nonnegative or nonpositive, giving the same conclusion for $e_i$ or $-e_i$. Hence $\sum_i g(p_i-x_i)(z_i-p_i)\ge0$. The subgradient inequality gives
\[
 \sum_i\psi(p_i-x_i)\le\sum_i\psi(z_i-x_i).
\]
For $\phi(t)=\max\{0,|t|-\|z-x\|_\infty\}$, the breakpoints are integers and $\psi=\phi$. The right side is zero, so $p$ meets the peak bound.

Set $y_i=\lfloor p_i+\theta\rfloor$ with a common threshold $\theta\in[0,1)$. Integer bounds and offsets ensure that rounding preserves all constraints, including the peak bound around $x$. For uniform $\theta$, each noninteger coordinate rounds up with probability equal to its fractional part. Thus $\mathbb{E}_\theta[\phi(y_i-x_i)]=\psi(p_i-x_i)$. Summing over $i$ gives the required bound for at least one $\theta$ since $\psi=\phi$ on integers.

The rounded raster changes only at $1-r$ for nonzero fractional parts $r$ of $p$. Each fractional coordinate lies strictly between its bounds and is incident to a tight arc with distinct endpoints, since otherwise $p_i=z_i$. The arc has integer weight, so each $r$ occurs at least twice. This gives at most $1+\lfloor n/2\rfloor$ rasters.
\end{proof}
With a fixed list order the index costs at most $\lceil\log_2(1+\lfloor n/2\rfloor)\rceil$ bits, or $o(1)$ bits per sample for one aggregate distortion constraint.

\textit{Sharp list size.}
Order the reduced fractions in $(0,1)$ by denominator, retaining multiplicities in the sequence $d_i$ of denominators. The maximum list size is $1+k$ for the largest $k$ with $\sum_{i=1}^k d_i\le n$. On coordinates sharing a fractional part $a/d$, the projection conditions sum to $\sum p_i=\sum z_i$ because all active arcs cancel and no bounds are active. Thus $d$ divides the group size. Conversely, for each selected $a/d$, require $d$ coordinates to be equal and give them $a$ ones and $d-a$ zeros in $z$. They project to $a/d$. Fix unused coordinates at zero. Splitting at $m=\lceil n^{1/3}\rceil$ gives $k\le m(m-1)/2+n/(m+1)=O(n^{2/3})$. An optimal code may need fewer than all threshold roundings.

\textit{Two choices can be insufficient.}
Consider equality groups of sizes $2,2,4$, with one binary value per group. The supplied raster has exactly one 1 in each group. At peak one every feasible source $(a,b,c)$ has base SSE $3+2c$. For $c=0$ a repair must end in 0 and match at least one of $a,b$. Thus at least two repairs ending in 0 are necessary. For $c=1$ such a repair incurs cost four in the last group and must match both $a,b$. Two choices cannot cover all four pairs. Three suffice, for example $000,110,111$, which are exactly the threshold roundings. This example concerns deterministic per-source distortion.

%% file: cross.tex
\subsection{When the message must be chosen before the raster}
\label{sec:fixedmessage}
Suppose the decoder receives $(z,H(x))$ and a message $g(x)$
chosen without seeing $z$. On a known support $S\subseteq\mathcal X$,
one map $g:S\to\{1,\dots,M\}$ must work for every $x\in S$ and
every $z\in\mathcal X$ within peak $B$ of $x$.
To recover $F(x)$, the least $M$ is the chromatic number of the
graph on $S$ joining $x,x'$ when
\[
 H(x)=H(x'),\quad \|x-x'\|_\infty\le 2B,\quad F(x)\ne F(x').
\]
Indeed, the first two tests say precisely that the two sources can
give the same record. A proper coloring therefore leaves a unique
answer for each attainable record and color. This is the
zero-error coloring argument of Witsenhausen \cite{witsenhausen}
applied to function recovery \cite{orlitsky}. If the message must
be $a(F(x))$ for a map $a$ on $F(S)$, identify all vertices with
equal $F$ before coloring.

For recomputation, each color class within a record must also fit
in one radius-$B$ ball centered in the required fiber. This extra
condition is automatic for coordinate projections, since overwriting
the reported coordinates of $z$ with their true values suffices.

\begin{proposition}[A gap that persists under repetition]
\label{prop:fixedpentagon}
For two eight-bit samples and $B=1$, a coordinate projection can
require one bit per copy when the encoder sees $z$ and
$\tfrac12\log_2 5$ bits per copy in the limit when it does not.
Both fixed message models attain the latter rate.
\end{proposition}
\begin{proof}
Use the full cube, $F(x)=x_1$, and let $H$ report $x_1$ except
that it reports a single erasure symbol on the five points
\[
 (0,1),\quad(2,0),\quad(4,2),\quad(3,4),\quad(1,3).
\]
Their first coordinates are distinct. Exactly the cyclic neighbors
have distance at most two. An erasure record thus admits at most
two answers, and every neighboring pair shares a record. With
access to the record the encoder needs exactly $2^m$ messages
on $m$ copies, by repeating a record with two answers.

On the five points the fixed message graph is the pentagon $C_5$.
On their $m$-fold product it is the strong power $C_5^{\boxtimes m}$.
Distinct tuples conflict precisely when each coordinate is equal
or neighboring. Any coloring extends to the full cube using only
$F$ values. Replace each first coordinate in $\{0,\ldots,4\}$ by
the index of its point in the displayed cycle and every other value
by index zero. In a shared record, unerased positions agree and
every difference must occur at an erasure, so conflicts are preserved.

One copy needs three colors. By Lov\'asz's pentagon theorem
\cite[Th.~2]{lovasz}, an independent set in the power has at most
$5^{m/2}$ vertices, so at least $5^{m/2}$ colors are needed.
For two copies, color the cyclic indices $(i,j)$ by $i+2j\bmod 5$.
No nonzero pair of changes in $\{-1,0,1\}^2$ preserves this color.
Pairing copies gives equality for even $m$ and needs at most
$3\cdot5^{(m-1)/2}$ colors for odd $m$, proving the rate.
\end{proof}

Restricting the message to a function of the desired answer can
itself cost arbitrarily many bits. Take $S=\{0,1\}^{2d}$,
$x=(u,v)$ with $d$ bits in each half, $B=1$, $H(x)$ the unordered
pair $\{u,v\}$, and $F(x)=u$. One bit recording whether $u>v$
lexicographically suffices. Yet $a(u)$ needs $d$ bits, since
$(u,v)$ and $(v,u)$ share the raster zero for every pair.
This restriction also breaks composition. With $G(x)=(u,v)$,
a function of $G$ transfers $H$ to $G$ in one bit and $G$ already
determines $F$, but the first bit need not be a function of $F$.

%% file: globalq.tex
\subsection{Winner locations with comparisons across blocks}
\label{sec:globalq}
Fix a feasible record $(z,H(x))$ and consider all eight-bit
rasters within peak $B$ of $z$ satisfying the recorded comparisons.
Larger raster indices win ties. Each arc $a\to b$ from loser to
winner imposes $x_b\ge x_a+\mathbf1_{\{a>b\}}$. The graph is
acyclic since $(x_i,i)$ increases strictly along each arc.
Propagate the clipped lower bounds $\max(0,z_i-B)$ forward and
the upper bounds $\min(255,z_i+B)$ backward to obtain the least
and greatest feasible vectors $l,u$.

\begin{proposition}[Exact marginal locations]\label{prop:globalq}
An index $i$ can win a block $W$ containing it exactly when
no directed path leads from $i$ to another member of $W$ and
\[
 (u_i,i)\ \ge\ \max_{j\in W}(l_j,j)
\]
in lexicographic order. Paths may leave the block and return.
\end{proposition}
\begin{proof}
Any such path would force a larger pair, and the inequality is
necessary by the bounds. Conversely, start at $l$, raise $i$ to
$u_i$, and propagate increases along outgoing arcs in topological
order. Every value stays below or equal to its counterpart in $u$
because $u$ satisfies all arcs. The result is feasible, and every
other member of $W$ remains at its least value. Thus $i$ wins.
\end{proof}

Even these exact marginal counts can overestimate the joint count
when multiplied. Use two adjacent $2\times2$ blocks in a $2\times4$
raster with indices $1$ through $8$ in row order, $z\equiv1$ and
$B=1$. The three rasters written in row order
\[
 01111010,\qquad 01121010,\qquad 02221020
\]
agree on every horizontal and vertical comparison and give winner
pairs $(5,7),(5,4),(2,7)$, respectively. Only $2,5$ on the left
and $4,7$ on the right have no outgoing internal arc. The missing
pair $(2,4)$ would force
\[
 0\le x_6<x_5<x_2\le x_3\le x_7<x_4\le2 .
\]

For exact enumeration, branch on the possible winners of the next
block. For each choice add arcs to that winner from every other
member of its block. These arcs encode the choice exactly, so the
proposition applies at every feasible prefix. The leaves count
distinct winner vectors. One node takes linear time in the current
graph size, since a reverse topological pass also marks vertices
with a path to the next block.

The tree can have $2^h$ leaves even with every grid comparison
recorded. Place $h$ blocks
$\left(\begin{smallmatrix}0&a\\1&0\end{smallmatrix}\right)$
side by side with the same $z\equiv1$ and $B=1$.
Choosing each $a$ independently in $\{1,2\}$ switches its winner
and leaves all comparisons unchanged, including those across seams.
E116 therefore uses the local counts for coding and restores all
crossing arcs when reconstructing the raster.

\subsection{Can one split retain a prescribed list?}
In each block select any subset of the upper candidates of the main text. The following test decides whether one set of integer crossing thresholds can keep every selected candidate attainable in its own block. Different candidates in the same block need not win simultaneously.

For any globally feasible $v$ use the tail thresholds $b_{ij}=v_i$. Write $h(v)$ for the least vector of the resulting product. It is obtained from $l$ by imposing all incoming lower restrictions $v_i+w$ and closing internal arcs. The upper restrictions cannot interfere because $v$ itself is feasible. Thus $h$ is monotone on feasible vectors.

Start at $v=l$. At each step raise every selected $i\in W$ to at least
\[
 \max_{j\in W}\bigl(h_j(v)+\mathbf1_{\{j>i\}}\bigr)
\]
and close the full graph forward. Reject if any entry exceeds $u$. Accept if the vector is unchanged. There are at most $\sum_i(u_i-l_i)$ strict updates within the box.

At a fixed point, start from $h(v)$ and raise just one selected $i$ to $v_i$. This respects the split bounds and all internal arcs since $i$ is an internal sink. It makes $i$ win. Conversely, suppose thresholds $b$ succeed and let $s$ be the greatest vector in their product, which exists by closure under coordinatewise maximum. It is globally feasible. On each crossing arc $s_i\le b_{ij}$, so $h(s)$ is at most the least vector of that product. Each selected candidate wins somewhere in the product, hence $s_i$ meets the displayed requirement at $v=s$. By monotonicity every iterate stays below $s$ and rejection is impossible. With all upper candidates selected, acceptance certifies $L=N=U$. Rejection rules out this certificate only.

%% file: packets.tex
\subsection{Encoding the local indices}
The value packets (E113) use one byte for the method, one for the block width, four for the big-endian JPEG-LS length and the complete JPEG-LS stream, followed by the message. The method fixes the streams to be read. The external format stores just the target ordinals. The always and upward controls append full position ordinals in raster order on all blocks or only on blocks with $t>\max(M,B)$, respectively. The compressed control uses zlib level six on the latter positions, each input position stored as one byte. The joint packet uses a single stream ordered by increasing target and then by raster index within the eligible set. The conditional packet sends target ordinals followed by eligible ranks. The choice of first maximum selects a witness for the value. It imposes no location requirement.

Each ordinal stream is partitioned into consecutive groups of at most 256 digits. Starting with zero, multiply the current integer by each radix and add the next zero-based digit. A group with product of radices $P$ uses the smallest whole number of big-endian bytes representing $0,\ldots,P-1$, zero bytes if $P=1$. Dimensions, block width, decoded base and earlier fields determine the radices and group boundaries. In particular the target ordinals are decoded before the conditional ranks. The unrounded log costs for the two block sizes are 1,181,081 and 653,829 bits for the conditional ranks. Byte rounding gives 1,240,784 and 680,528 bits.

The location packets (E116) contain one byte for the width, four for the length of the comparison packet, that entire packet and the rank stream. The fixed control appends four or six bits per position. The new task explicitly requires the last maximum, which agrees with the direction of the weak arcs. At a sink the raw upper bound already equals its propagated upper bound. To form the local lists it is enough to propagate lower bounds and compare these upper endpoints with the largest lower pair. For reconstruction the decoder uses a topological ordering of all arcs, including those across seams, to propagate the upper caps and then the raised values. The tests include every adjacent pair on the incomplete borders.

\textit{A second decoding pass (E118).}
We checked the procedure for all 6,561 pairs of ternary $2\times2$ sources and starting images. The initial image on photographs is the pair-transfer reconstruction from the comparison prefix. At each round of the second pass, mark the first violated arc incident to each vertex in a fixed order. We scan horizontal edges, then vertical edges, each in raster order. Arcs to winners follow in block raster order and then in raster order within each block. Select every arc marked at both ends. These form a matching and include the first violated arc whenever there is one. Apply the integer transfers on this matching, clipping to $[0,255]$. Retest the pending violations and all arcs incident to changed endpoints, then verify every arc at termination. For $4\times4$ and $8\times8$ blocks, respectively, this pass used 1,376,787 and 1,308,635 pair moves across all images. The encoder, ranks and packet lengths were unchanged.

\textit{Crossing comparisons (E120 and E121).}
The new packet uses the same framing and a prespecified decoding rule for the propagated candidate lists. The block side, prefix length and comparison prefix are unchanged. The two suffix conventions are evaluated separately. To support switching conventions one can reserve a high bit of the existing side byte. Repacking decoded winners with the local lists reproduces every original E116 packet hash. The propagated code also reproduces every E116 forward-closure raster hash. In the small-grid test, 8,113 admissible source cases on $2\times4$ arrays form 628 comparison cells. For each cell we compared the set of attainable winner pairs by enumeration against the upper and all four lower products. All inclusions held, and the bounds agreed in 625 cells. For all 3,212 choices of prescribed sublists in these cells, the monotone test agreed with exhaustive threshold search, including 12 infeasible choices. In a separate example with $B=1$, take source rows $2331,3213$ and base rows $2230,3203$. The first three splits each give two pairs. The fourth gives all four attainable pairs.

\subsection{Checking the counts for individual records}
E114 compares each proposed cover with exact set cover on small alphabets, using all nonempty cells and all centers of the required value. The scalar grids give 47,330 cells and 18,480 joint records after grouping by base and task. The overlapping maxima give 296,111 cells. Every integer count agrees. For alphabets with gaps the enumeration uses the actual smallest attainable coordinate in the local alphabet when constructing the packing. The main results use consecutive gray levels.

E113 also checks all compatible source and base pairs of four samples on alphabets from zero to two and zero to four at peak one and two, respectively. E116 checks the 2,401 compatible pairs on a ternary $2\times2$ block at peak one, and 32 synthetic packets. In the photographic replay the original comparison packet hashes and the transfer output hashes match the reference on every image.

%% file: edgetest.tex
\subsection{An exact test for seeded connectivity}
A local threshold can change the fate of a long edge. Repeating a complete graph traversal for each edit is unnecessary when the desired output is fixed. On a finite directed graph $G=(V,E)$, let each site be closed, ordinary or a seed. Write $W$ for the open sites (ordinary sites and seeds), $H\subseteq W$ for the seeds, and $R$ for the required output. Paths of length zero are allowed. Define the exterior boundary
\begin{equation}
 \partial^+ R=\{v\notin R:\exists u\in R,\ (u,v)\in E\}.
\end{equation}
Let $\mathcal S$ be the strongly connected components with no incoming arc from another component of $G[R]$.

\begin{theorem}[Fixed reachable set]
\label{thm:reach}
The set reachable from $H$ through $W$ equals $R$ if and only if
\begin{align}
 R\subseteq W,\qquad &W\cap\partial^+ R=\varnothing,\label{eq:boundary}\\
 H\subseteq R,\qquad &H\cap A\ne\varnothing\quad(A\in\mathcal S).
 \label{eq:source}
\end{align}
After $O(|V|+|E|)$ preprocessing, a simultaneous change at $k$ known sites can be checked and committed or undone in $O(k)$ time.
\end{theorem}
\begin{proof}
Every reachable site must be open and each seed is reachable. An open exterior neighbor of $R$ would also be reached. Any path to a source component must start there, since a path reaching precisely sites in $R$ cannot enter that component from outside it. Conversely, the condensation of $G[R]$ is a finite acyclic graph. Every component is downstream of a source, each source contains a seed, and the paths within $R$ are open. Every path leaving $R$ is blocked at its first exterior site.

Store target and boundary membership, source labels and seed counts. Count violations of the vertex conditions in \eqref{eq:boundary}--\eqref{eq:source} and sources with zero seeds. Each changed site alters a constant number of entries. Apply all changes before checking that both counters vanish, so a simultaneous seed exchange within one source is allowed. Reversing the changes restores the previous counts.
\end{proof}

This test also covers an empty target, which requires no seeds. For undirected graphs each connected component of the target is a source. No component outside the target needs to be maintained. If adjacency itself changes, the stored boundary and components may be invalid.

\begin{figure}[t]
\centering
\includegraphics[width=\columnwidth]{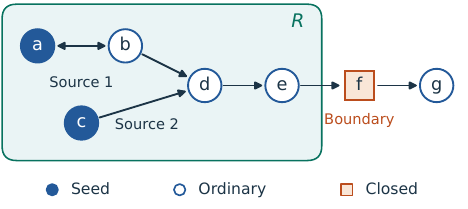}
\caption{A fixed target $R$ with two source components. A seed can move from $a$ to $b$ in the same update. Removing the only seed at $c$ would lose a source. Opening $f$ would leak outside $R$, even if all target sites stayed open.}
\label{fig:target}
\end{figure}

If states could be assigned independently, the number of assignments producing $R$ would be exactly
\begin{equation}
 2^{|V|-|\partial^+ R|-\sum_{A\in\mathcal S}|A|}
 \prod_{A\in\mathcal S}(2^{|A|}-1).
\end{equation}
Boundary sites must close. Each source has two open states per vertex and excludes the all-ordinary configuration. Other sites inside $R$ may take either open state, and sites beyond its boundary may close or be ordinary. An image filter couples these choices. The formula counts state maps, without asserting that every map can be realized by an image. Fig.~\ref{fig:target} illustrates the distinction between source coverage and confinement.

\subsection{Implementing the test for Canny}
We use the CPU implementation of Canny in OpenCV 4.12.0 with an unblurred input, $3\times3$ Sobel derivatives and magnitude $|g_x|+|g_y|$. After nonmaximum suppression, surviving magnitudes above 50 are open and those above 150 are seeds. Connectivity uses the eight neighbors. 

For reconstructed left, upper and upper-left samples $a,b,c$, the prediction is $\operatorname{median}(a,b,a+b-c)$. We use the sole available neighbor on the first row or column. Starting from $x$, we scan in raster order. We leave the top-left pixel unchanged, clip each subsequent prediction to the permitted interval, and try values one gray level at a time from the clipped prediction back toward the original. We accept the first feasible value. Each trial changes gradients within radius one and potentially suppressed states within radius two. Thus at most 25 sites need to be examined by Theorem~\ref{thm:reach}, irrespective of the edge length. A control uses the identical scan but rejects any change in a local three-way state. The original value remains feasible at each step because unvisited pixels retain their original values.

\subsection{Native edges and the additional distortion control}
Sobel uses replicated borders and suppression uses zero exterior magnitudes. Let $u=|g_x|$, $v=32768|g_y|$. When $v<13573u$, a horizontal maximum must exceed the left magnitude and equal or exceed the right. When $v>79109u$, apply the same convention from top to bottom. Otherwise require strict superiority over both diagonal neighbors, using the descending image diagonal for $g_xg_y\geq0$.

For the additional SSE control use a periodic screen indexed by row and column modulo four,
\[
 A=\begin{pmatrix}0&8&2&10\\12&4&14&6\\3&11&1&9\\15&7&13&5\end{pmatrix}.
\]
For $k=0,\ldots,16$ the allowable change at each pixel is $3+\mathbf1_{\{A_{ij}<k\}}$. For each of these 17 screens repeat each scan independently. The resulting rasters are coded with lossless JPEG-LS and checked by decoding. No screen identifier is needed.

\textit{Additional photographs and a separate payload.}
On the 100 native-size BSDS300 test images decoded to color and converted to grayscale, minimize (bytes, SSE, $k$) for the three-state scan subject to its $k=16$ SSE ceiling. Use the selected control's SSE as the ceiling for the final-map search over the same 17 screens. The control is itself admissible. The two mean squared errors are 7.622 and 7.432, respectively. Mean rate falls by 0.07344 bits per pixel.

For each $\mathrm{NEAR}=0,\ldots,4$, rerun Canny on the JPEG-LS reconstruction. Pack the source map and its exclusive-or with the new map separately in raster order, most significant bit first. Compress both with zlib at level six. Send a mode byte, a four-byte big-endian stream length, the JPEG-LS stream and the shorter payload. Decode each packet and minimize bytes under the final-map SSE ceiling. This external interface selected $\mathrm{NEAR}=4$ on 91 images and 3 on nine, with MSE 6.003.